\documentclass[reprint]{JASAnew}
\usepackage{tipa}
\usepackage{lmodern}
\usepackage{hyperref}

\begin{document}

%% put this title in just to estiamte space 
\title[Phone Interpolation in TTS Phonetic Continua]{Examining Phone Interpolation in Text-to-Speech Continua for Speech Perception Research: A Test of the Ganong Effect}
%% POTENTIAL TITLES HERE
%% Examining the Ganong Effect with Phone Interpolation in TTS
%%
%% Examining Phone Interpolation in TTS for Phonetic Continua: The Ganong Effect
%%

%% Examining TTS Phone Interpolation for Phonetic Continuum Creation: The Ganong Effect

\author{Ariadna Sanchez}
\author{Nicholas Sanders}
\author{Jeremy Steffman}

\affiliation{The University of Edinburgh}

%% include multiple emails? 
\email{ariadna.sanchez@ed.ac.uk\\nicholas.sanders@ed.ac.uk\\ jeremy.steffman@ed.ac.uk}

\thanks{\\Authors declare equal contribution}

\preprint{Author, JASA}		%  if you want want this message to appear in upper left corner of title page

\date{\today} 

\begin{abstract}
Text-to-speech (TTS) technology has increasingly been used and investigated in speech research.  Here we pursue and evaluate a novel application of TTS: the generation of phonetic continua for speech perception research by interpolation through a TTS embedding space. This process creates continua between /p/ and /b/ (for example) by interpolating the internal TTS representation for those phones, without manual manipulation or resynthesis. Focusing on word-initial cues to stop voicing, we assess the acoustic result of TTS interpolation, finding high-variability but generally-expected variation in three measured cues to word-initial stop voicing: voice onset time (VOT), post-release F0, and following vowel duration. To examine how these continua are perceived, we carry out a conceptual replication of a classic Ganong effect study. We find similar response patterns for the TTS interpolations to a highly-controlled and more-traditional manipulation of VOT. Despite variability in the acoustics of TTS interpolations, listeners evidence a similar influence of lexical information to the controlled comparison case (which used TTS outputs as base files for manipulation). Listeners also exhibit expected cue weighting for the three measured cues to voicing. We conclude by considering the benefits, drawbacks, and use cases for this novel application of TTS in speech research.  
\end{abstract}

%% pacs numbers not used

\maketitle
\maketitle
\pagestyle{plain}
\thispagestyle{plain}

\section{INTRODUCTION}

Text-to-speech (TTS) models are able to generate synthetic speech samples with good intelligibility and quality and are increasingly used in a myriad of applications where text is read out loud to the user (e.g., screen readers, voice assistants). TTS models have also recently been investigated in speech perception research of various kinds, including as stimuli for perceptual learning and cue weighting studies (e.g., \citealp{calandruccio2025testing,cohn2024people,fatehifar2025applications,huffaker2026using,pycha2024influence,zellou2023listener}). In some of these applications, TTS stimuli are generated, and subsequently manipulated by researchers. For example, given a TTS output, researchers can manipulate the F0 of an utterance, or formants of a vowel, in Praat \cite{boersma2011praat}.  One goal of manipulation of this sort can be the generation of \textit{phonetic continua} which interpolate a cue or set of cues between two categories. The use of TTS here can be seen as generating base files for subsequent manipulation. While this certainly constitutes a viable approach and may save researchers some time in recording speech materials, the work of manipulation remains the same, with the same (possible) drawbacks of (1) being a time-consuming endeavour and (2) producing stimuli with varying degrees of naturalness. 

What we propose, evaluate, and explore in this work is a more radical use of TTS for the purpose of generating phonetic continua. In essence, we move the interpolation between phones/phonemes \textit{upstream}, that is, earlier in the TTS stimulus generation process. We propose interpolating between two phone embeddings within the TTS model: combining two TTS phone representations in weighted proportions prior to the encoder of the TTS model, which generates synthesised speech. What is generated is effectively a continuum between the model's representation of /b/ and /p/, for example, with no manual or partially-automated signal-processing manipulation involved. 

To examine how such interpolations are realised, and critically, how they are perceived by listeners, we conduct a conceptual replication of the classic Ganong effect \cite{ganong1980phonetic}, while manipulating continua for word-initial stop voicing (the Ganong effect is described in more detail below). We generate stimuli by TTS interpolation, and a ``traditional'' method for six word-nonword sets: \textit{beef-peef, dark-tark, gift-kift} (a voiced stop is initial to a real word), and \textit{beece-peace, darp-tarp, giss-kiss} (a voiceless stop is initial to in a real word). 

The general goals are the following. First, to measure how TTS phone interpolations are realised acoustically, across three well-studied cues to voicing (voice onset time, vowel duration and onset F0). Second, to assess, in relation to a more-traditional stimulus creation method, how TTS interpolations are perceived in the context of a Ganong effect study. Third, to evaluate how, if multiple acoustic dimensions are manipulated in TTS interpolations, listeners weight these dimensions in relation to what is known about listeners' perception of cues to stop voicing in general. In sum, we hope to provide a useful demonstration of this new method for continuum creation, and evaluation of its pros and cons, concluding with recommendations and possible use cases.

\section{PREVIOUS WORK}
\subsection{Embedding interpolation in Text-to-Speech}

Previous work has explored interpolating embeddings of different parts of a Text-to-Speech model to achieve variations in the synthetic output. The most commonly studied one is interpolating between speakers for different objectives: (1) to augment a dataset with new, unknown speakers \cite{kerle2023speaker, liu2025interpolating}, (2) to create more tailored speakers for applications where there is no target speaker \cite{grekas2010speaker, francis2025interpolating}, (3) to improve TTS model robustness \cite{valles2021improving}, or (4) to generate synthetic versions of a patient to accustom them to their new voice post oral cancer surgery \cite{halpern2026severity}.

Beyond speaker interpolation, others have investigated interpolating parts of the TTS model that condition other speech attributes, e.g., emotion \cite{um2020emotional, nosek2021explicit}, or phones \cite{balakrishna2014generating, zhou2024accented}. Unlike what we propose in this work, phone embedding interpolation was explored in \citet{balakrishna2014generating} and \citet{zhou2024accented} to create a continuum between two accents in the synthetic output by interpolating Grapheme-to-Phoneme model outputs.

Most of these works (particularly those in speaker interpolation) propose linearly interpolating between two embeddings, controlled by a scale factor between 0 and 1 \citep{kerle2023speaker, francis2025interpolating, liu2025interpolating, halpern2026severity}. This is in line with the method that we propose in this work to obtain TTS phone interpolations. Though some other work has argued for other non-linear types of interpolation, e.g., polar interpolation \cite{valles2021improving} or spherical linear interpolation \cite{liu2025interpolating}, recent work concludes that linear interpolation is sufficient when interpolating speaker embeddings, as their findings suggests that relevant information is encoded in the lower dimensions \cite{kamper25_interspeech}. This finding suggests that the same could apply to phoneme embeddings.

\subsection{Interpolation in speech perception research}

Very broadly speaking, speech research has determined that phonological contrasts in spoken language
%, e.g., the difference between /b/ and /p/  (as making the meaning distinction between ``bee'' and ``pea''), 
are manifested in a constellation of acoustic correlates (as measurable from the speech signal). These correlates \textit{may} exert an influence in listeners' perception of the contrast, with varying degrees of importance (e.g., for an overview, \citealp{eisner2018speech,schertz2020phonetic}). 

One classic method used to investigate the perceptual relevance of an acoustic dimension in speech is to create phonetic continua, which vary the value of that acoustic dimension. For example, perhaps one of the best-studied cues for stop voicing contrasts (e.g., /b/ vs. /p/, /d/ vs. /t/, and /g/ vs. /k/) is voice onset time (henceforth VOT). This refers to the time interval between the release of a stop closure (e.g, at the lips for /p/) and the production of voicing at vocal folds. When this time interval is ``negative'' such that voicing precedes release, near-zero, and up to approximately 30 ms, English-speaking listeners perceive a ``voiced'' stop /b/,/d/,/g/.  (Notably, when VOT is positive this is a ``voiced stop'' in name only since it is classified phonetically voiceless and unaspirated.) %English VOT for this category of stop is variable. ``True voicing'' with negative VOT  is possible in English, and varies across speaker, dialect, and word stress but is less-common especially in word initial position (in English), unlike ``true voicing'' languages (e.g. \citealp{clayards2008perception,davidson2016variability,dmitrieva2015phonological}). 
When VOT is \textit{longer} than 30ms, with an audible period of post-release aspiration, listeners perceive a stop to be voiceless. This is classically investigated by interpolating VOT values from, e.g., 0-60 ms linearly in, e.g., 10 ms steps, in stimuli which are then categorised by listeners. For VOT specifically, sudden and non-linear shifts in perception are documented, which have historically been understood as auditory or linguistic-category-based warping of the perceptual space (also assessed with ABX and AX discrimination tasks using steps from the same interpolated continua). Much has been said to this effect in the literature \cite{repp1984categorical,mcmurray2022myth}. Relevant to the present study we simply wish to emphasize that large parts of this research, and indeed a large portion of the advancements made in speech perception research in general, have relied on interpolated continua. Often, this is interpolation of just one acoustic parameter like VOT, though it can also involve co-interpolation of several acoustic parameters, or orthogonal manipulation of two acoustic parameters to arrive at a 2 $\times$ 2 continuum-grid \cite{idemaru2011word,schertz2020phonetic}. This type of interpolation is typically done manually, or with bespoke software or scripting tools, and is generally time consuming. It has, however, the advantage of tight and explicit control over what is changing along interpolated continua, and affords the possibility to test relative cue weighting for specific acoustic correlates of interest, for example assessing primary versus secondary cues.

Another use of interpolation in speech perception research has been used to examine what we will call, generically, ``context effects''. In these types of studies, the goal is generally not to study the perceptual import of a particular cue or set of cues, but rather to generate relatively ambiguous stimuli, which will be situated in the inner parts of a continuum, e.g., a VOT value at 35 ms will likely be ambiguous and be perceived variably as /b/ vs. /p/. These continua are then placed in different contexts which manipulate some aspect of the surrounding speech (or non-speech). This could, for example, be the variation in contextual speech rate or spectral features \cite{stilp2020acoustic}, or something related to linguistic structure, such as whether the continuum is embedded in a real word or non-word (discussed below in section \ref{ganong-review}). In this application of interpolation, because particular cues are (typically) not of interest, wholesale spectral blending can be used, effectively interpolating between the spectra of the relevant speech intervals (e.g., \citealp{colby2018role,mitterer2018allophones}). 

As noted in the introduction, what we propose in this study is effectively an extension of this general idea to using embedding interpolation of the sort described above. In essence: instead of interpolating specific acoustic parameters (as in classic speech perception work), or interpolating whole spectra, we propose moving interpolation ``upstream'', to generate weighted combinations of TTS phone embeddings of, for example, /p/ and /b/. The main advantages of such a method the ability to (1) create large numbers of continua quickly, and (2) to (potentially) expand the types of phonological contrasts which are tested.\footnote{Indeed, a disproportionate amount of speech perception research has focused on contrasts like those for stop voicing which are relatively easy to create, e.g., by changing VOT.}

\subsection{Text-to-Speech in speech perception research}

As TTS becomes pervasive, speech research (particularly speech perception research) has started examining TTS speech in various ways. Here, we do not engage in a comprehensive overview, but rather discuss two illustrative cases which are relevant to this study.
%which show broadly how listeners process TTS cues, and how TTS has been examined in this light. 
In \citet{zellou2023listener}, the authors were interested in perceptual learning for speech, whereby a lexical learning signal (e.g., an unclear or deviant sound within a clear lexical frame) leads to a re-mapping of acoustic information to sub-lexical categories (e.g., \citealp{norris2003perceptual,sanker2026perceptual}). For example, as in \citet{zellou2023listener}, exposed listeners to words like ``bib'' and ``ship'' where the vowel is modified to be like \textipa{[bEb] and [SEp]}. This leads listeners to effectively learn that the speaker produces \textipa{/I/} in this atypical fashion. Subsequent categorisation of the \textipa{/I/-/E/} contrast (from along a continuum) will show an expanded \textipa{/I/} category, i.e. more \textipa{/I/} responses. TTS was used in the training phase of this study, where unusual pronunciations of words like ``bib'' as \textipa{/bEb/} were generated by an orthographic prompt (e.g., ``beb''). This notably does not involve the creation of any continua. However, the test continuum was created by formant resynthesis using a Praat script \cite{winn2019vowel}, taking TTS base files for ``sit'' and ``set'' as continuum endpoints.  The authors observed perceptual learning on the basis of the TTS training stimuli, whether or not that voice was paired with a human or non-human (device) guise. This indicates, broadly, that TTS stimuli in this domain is processed in a way that is not-unlike perception of (manipulated) human speech. %\citep{norris2003perceptual}. %  Perceptual learning also generalised to novel voices (unheard during lexically-biasing exposure) including from TTS-device-guise to TTS-device-guise, suggesting that listeners process TTS speech as a possible class/category of speech within-which generalisation of perceptual learning occurs. 

\citet{huffaker2026using} engaged in a similar methodological approach, i.e. manipulating TTS speech after it is generated to examine listener's perception particular cues. The authors in this study examine so-called ``dimension-based statistical learning'' (DBSL) for two cues to word-initial stop voicing: VOT, and the F0 in the following vowel.  They built on studies which have used manipulated natural speech to examine how, when the relationship between VOT and post-release F0 is varied, listeners re-weight F0 as a secondary cue to voicing. The general finding is that a reversal of the canonical (for English) cue relationship between VOT and F0 leads to effective down-weighting of F0 which becomes a weaker, absent, or sometimes reversed, voicing cue (e.g., \citealp{idemaru2011word,segger2026}). The authors generated TTS sentences and then manipulated F0 to show a canonical relationship with VOT (and possibly other cues, which they do not report) or a reversed one. Mirroring previous results, listeners did effectively downweight F0 in the reversed condition, showing that the Praat-manipulated TTS files were (1) suitable for inducing learning, and (2) processed in a comparable way to manipulated human speech. 

Both of the aforementioned studies illustrate a growing interest in how listeners process TTS speech, and the practical applications of TTS for speech perception research. More generally, they give us some expectation that listeners' perception of TTS speech will mirror their perception of (manipulated) human speech: i.e., perceptual learning based on lexical learning signals, and re-weighting of acoustic cues in DBSL obtains with TTS speech. What neither of the aforementioned two studies answers is how this will play out in the TTS phone interpolation method that we propose and examine here.

%The present study is an exploration of this approach. We examine how listeners perceive TTS blends of this sort in a classic speech perception test case, and in comparison to continua that are created in a more traditional way. We also examine the acoustics of the TTS embedding blends, asking which acoustic parameters are changed, and how they predict listeners' perceptual responses. 

\section{The present study}
\label{ganong-review}

This study examines lexicality influences (i.e. the Ganong effect) in the perception of word-initial stop voicing in English. This test case falls under the umbrella of ``context effect'' research in speech, which we will call lexical context. In essence, does the relevant cue exist in a real word or non-word? The classic finding (since very well-studied and replicated) comes from \citet{ganong1980phonetic}; hence the colloquial designation as ``the Ganong effect''. In that initial study, VOT continua (of the sort described above) were placed in one context where the long-VOT (voiceless) endpoint created a word, e.g., /pis/ ``peace'' as compared to the non-word /bis/. In the other context, the short-VOT (voiced endpoint) created a word, e.g., e.g., /bif/ ``beef'' as compared to the non-word /pif/. In \citet{ganong1980phonetic}, and many subsequent iterations, the manipulation of word/non-word context is achieved by manual cross-splicing of the coda consonant, leaving constant the post-stop vowel. The general finding in these studies is that listeners shift perception of the continuum based on this lexical context: the same exact cue value, especially when ambiguous, tends to be interpreted as /p/ when in a context that would make a real word ``peace'' and /b/ when in a different context that would make a real word ``beef''. Much has been said in the literature about how effects like this inform an understanding of the cognitive architecture of the speech perception system and interplay between lexical and sub-lexical processing \cite{kingston2016eye,mcclelland1986trace,mcclelland2006there,mcqueen2009no,norris2000merging,norris2008shortlist}. Relevant for our purposes here, it is simply a well established empirical effect. This allows us to test how interpolated phones are perceived in general, and in relation to lexical information. This provides a sanity check and comparison case to a more-standard method for continuum interpolation, also included here. 

Also relevant to our test case are several other cues which distinguish stop voicing (in a word-initial stressed-syllable context, in English). As noted above, VOT is a well-studied acoustic correlate distinguishing the contrast in production and perception. Two other acoustic correlates are relevant to mention here. The first is the aforementioned post-release F0 (manipulated in \citealp{huffaker2026using}), which is canonically higher in voiceless (i.e. aspirated) stops in English (e.g., \citealp{clayards2017individual,schertz2020phonetic}).\footnote{This may be a by-product by the laryngeal configurations which produce aspiration in these stops, and/or a controlled contrast enhancement strategy\cite{dmitrieva2015phonological}.} Secondly, vowel duration (if defined as starting at the onset of periodicity after stop release), is generally shorter in voiceless stops in English \cite{clayards2017individual}, trading with the duration of aspiration \cite{winn2020manipulation}. Both post-release F0 and vowel duration are perceptually relevant, though clearly to a smaller extent than VOT (e.g., \citealp{idemaru2011word,toscano2012cue}). On this basis they could be classified as secondary cues to the voicing contrast. %, and VOT considered the primary cue.

\begin{figure*}[!t]
\includegraphics[width=1\textwidth]{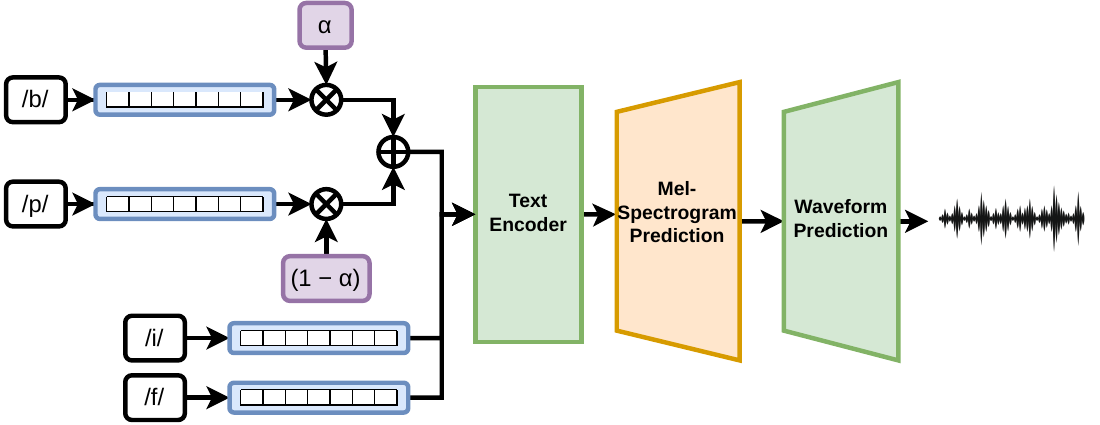}
  \caption{Diagram of the TTS interpolation method, for the continua \textit{beef-peef}. $\alpha$ (shown in purple as a value between 0 and 1) defines the scale factor between the embeddings for /b/ and /p/. These phone inputs are encoded on the left hand side of the diagram (resulting in the blue vectors), the interpolated phone is calculated before the full sequence is passed to the text encoder (shown in green), subsequently the mel-spectrogram predicting components (represented in orange) and waveform prediction (i.e., the vocoder represented in green). Note we use the term ``phone'' in keeping with the TTS literature, though these also correspond, in this case, to English phonemes.}
\label{fig:architecture}
\end{figure*}

\subsection{Research goals and questions}

%Our goal is to explore if/how TTS can be used to create stimuli for speech perception experiments with the aforementioned interpolation approach. 
This goal of the study can now be restated as specific research questions:

\begin{enumerate}
    \item How do three cues to word-initial stop voicing (VOT, onset F0, and vowel duration) vary in TTS phone interpolation?
    
    \begin{enumerate}
    
    \item{Do they change linearly, non-linearly, or not at all? Do they correlate? At present, it is simply unknown how phone representation interpolations will map to acoustic output.}

    \item{How variable are  \textit{other acoustic features} which are not expected to change substantially from TTS representational interpolations? We examine formant and F0 contours across the vowels.}
    \end{enumerate}

    \item In the context of the Ganong effect, how do listeners process both acoustic and lexical information for these TTS interpolations?

    \begin{enumerate}
    
    \item{Are lexical influences on speech perception (i.e., the Ganong effect) observed? How does this compare to a test case where stimuli are manipulated in a more traditional way?}

    \item{If multiple acoustic dimensions are changing in the TTS phone interpolations, how are they weighted by listeners? Does expected cue-weighting obtain whereby VOT is a primary cue and the others are secondary cues?}

    \end{enumerate}
    
\end{enumerate}

\section{METHODS}

The perception data, analysis script, and stimuli for the study are available on Zenodo at \url{https://zenodo.org/records/24716734}. 

\subsection{Creation of stimuli via phone embedding interpolation}

In order to generate the TTS interpolated stimuli, we selected the model Matcha-TTS \cite{mehta2024matcha} due to its use of phone inputs. Other TTS models which utilise phone-level inputs could also be used (e.g., GradTTS from  \citealp{Popov2021GradTTSAD}), but we selected Matcha-TTS due to its fast CPU inference and high performance. We used the checkpoint trained on LJSpeech \cite{ljspeech17} because it is a single speaker system which has been shown to outperform similar models on the same dataset in terms of Automatic Speech Recognition (ASR) Word Error Rate and perceived naturalness ratings \cite{mehta2024matcha}. Input words were phonemized using the same grapheme-to-phoneme pipeline than in Matcha-TTS, implemented with \textit{phonemizer} \cite{Bernard2021}. For each stimulus, we identified the word-initial phone defining the target voicing contrast, e.g., /k/ and /g/ in \textit{kiss--giss}. We only manipulated the word-initial phone representation that defines the target voicing contrast; we left the remaining phone sequence unchanged.
Let $\mathbf{v}_1$ and $\mathbf{v}_2$ denote the learned Matcha-TTS embeddings corresponding to the two phones defining a contrast. We constructed an interpolated representation via a convex combination
\[
\mathbf{v}_{new}=(1-\alpha)\mathbf{v}_{1}+\alpha\mathbf{v}_{2},
\]
where $\alpha \in [0,1]$. The embedding at the target phone position was replaced by $\mathbf{v}_{new}$, and the resulting sequence of phone embeddings was passed through the remainder of the TTS model without further modification. The values $\alpha=0$ and $\alpha=1$ represent the two endpoint representations of the voicing contrast along the continuum, while intermediate values are linear interpolations between these endpoints in the model's phone embedding space. We created 11 steps in the interpolation with increments of 0.1 between each step (as in: 0,0.1 \dots 0.9,1.0). Fig~\ref{fig:architecture} shows the overall TTS pipeline, showcasing the example of interpolating between phone embeddings /b/ and /p/ for the word pair \textit{beef -- peef}. After the phone embedding modification, this is passed to the remaining (unchanged) components of the TTS model. %and synthesizing the final waveform of the complete phone sequence.

As shown in Fig~\ref{fig:architecture}, the phone embedding interpolation does not directly manipulate any acoustic parameter. Unlike a traditional phonetic continuum that explicitly varies acoustic parameters (e.g., VOT), the manipulated variable in this case is a latent representation of the phone. The resulting acoustic realization of phone embedding interpolation is therefore determined by the model's learned manifold in the phone embedding space, which may involve simultaneous changes in multiple acoustic dimensions. The extent to which acoustic- and perceptually-relevant dimensions are interpolated is one core question that we examine in this work. 
 %% JS continue here..

\subsubsection{Acoustic measurement of interpolated stimuli}

\begin{figure*}[!t]
\includegraphics[width=\textwidth]{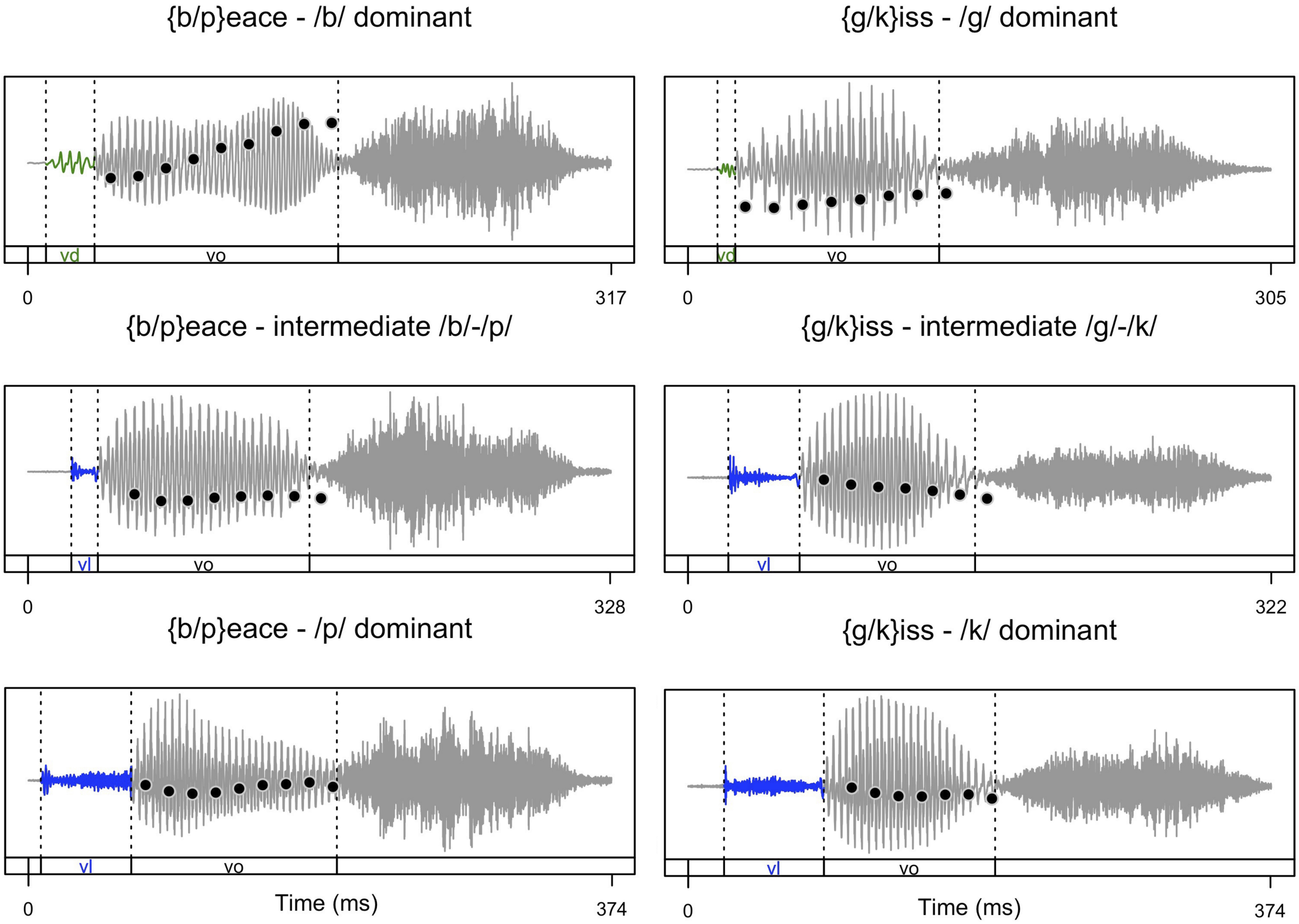}
  \caption{ Waveforms of representative interpolated TTS stimulus examples,  with one word frame in each column. The waveform is overlaid with an F0 track (black points) with an F0 range of 50-500 Hz on the y axis (not on the figure). The three rows show different interpolation proportions with voiced-dominant (step 2/11 for bilabial 3/11 for velar), more-balanced (6/11), and voiceless-dominant (11/11) interpolations. Examples of segmentation for VOT (vd = negative VOT, vl = positive VOT), and vowel duration (vo) are indicated by dashed lines.}
\label{fig:examples}
\end{figure*}

VOT and vowel duration for each of the 66 stimuli were segmented manually (by author JS). Segmentation of VOT was based on the identification of two landmarks: stop release and onset of voicing. In ``true voiced'' stops (exemplified in the first row of Figure \ref{fig:examples}), voicing precedes release, and is identified as the appearance of low-frequency, low-amplitude periodicity. For cases like these, the release was segmented as the sudden change to high amplitude voicing in the vowel, which might be accompanied by some aperiodic (burst) noise. In these cases, VOT was measured as negative, following convention, because voicing precedes release. For (phonetically) voiceless stops, the segmentation identified the release as the sudden burst and subsequent aperiodic noise characterising that burst and (possible) subsequent aspiration. The onset of voicing was identified as the appearance of periodicity in the waveform, taking the first zero crossing in the waveform where this periodicity begins as the landmark. Here, following convention, VOT is measured as positive because voicing follows release. Examples of this type of segmentation are shown in the bottom two rows of Figure \ref{fig:examples}. 

The vowel was segmented to start at the end of the VOT interval, and to end when higher-intensity periodic energy characterising the vowel transitioned to the subsequent voiceless fricative or stop, again using the nearest zero-crossing in the waveform as an acoustic landmark. Notably, for the {d/t}arp-{d/t}ark this meant that the rhotic was segmented to be included in this interval; across tokens it was difficult to delimit a consistent boundary, and acoustic cues to rhoticity were also somewhat variable. Therefore, though we subsequently refer to this interval as ``vowel duration'' it should be noted that this includes the coda rhotic for the alveolar stop pairs. Examples of vowel segmentations are provided in Figure \ref{fig:examples}. This figure gives representative examples of the TTS interpolation output, which will be discussed more in subsequent sections. 

We measured F0 and formants automatically with VoiceSauce \citep{shue2010voicesauce}. F0 was measured using the STRAIGHT algoritm \cite{kawahara2005nearly}, and formants were measured using the Snack algorithm \citep{sjolander2001snack}; onset F0 was subsequently measured as the mean F0 in the first 10\% of the vowel interval. We also visualise F0 and formant measurements across the vowel interval taking measurements for 10 equally-spaced measurement points ( averages within each 10\%), as computed in VoiceSauce. This data will be presented and discussed subsequently from Section \ref{blend_stim_acoustics}.

\subsection{Manually-created stimuli}

As a representative alternative to stimulus creation using a more-manual (though also automated) method, a Praat script \cite{winn2020manipulation} was used. The base files which were input were the interpolated stimuli \textit{endpoints}. By using the same base files, we have a relatively-comparable case, intended to exemplify a typical continuum creation approach to compare against perceptual results from the TTS-interpolation continua. 

The final/coda consonant(s) ( manipulating lexicality) was cross-spliced as is typical, therefore matching the vowel interval across word frames. As an example, the continuum endpoint ``gift'' was taken as a starting point, and vowel onset was taken as the point from which the ``cut-back and replace'' method of \citet{winn2020manipulation} was implemented. An analogous ``giss'' \textipa{[gIs]} base file was created by cross-splicing [s] from the TTS-generated \textipa{[gIs]} file. As such, the post-burst vowel interval is identical, and only the coda fricative differs (though conventional, this level of control may not always be ideal for naturalness, as formant transitions may not always match the coda consonant where cross-splicing has occurred). 
%, but the (non-)words were judged to sound like clear renditions in all cases. 
The cut-back and replace method co-varies VOT and vowel duration by splicing away portions of the vowel interval, replacing it with burst and aspiration noise from a voiceless/aspirated token, in this case ``kiss'' for both /g/ input files (see \citealp{winn2020manipulation} for details). As such, increasing VOT corresponds to decreasing vowel duration, and the created stimuli are not strictly a VOT (only) continuum. As discussed in \citet{winn2020manipulation}, this mirrors how these cues trade in production, and should contribute to increased naturalness. 
We also opted \textit{not} to manipulate F0 for simplicity, though it is possible in \citet{winn2020manipulation}. F0 was kept at the value of the input /g/ files (having an identical vowel)  with the TTS interpolations, there were 11 steps, and VOT ranges were set to be 0-60ms for bilabials, and 10-70ms for alveolar and velar sets. 

Note that the goal here is \textit{not} necessarily to manipulate the same cues or range of cue values as in the TTS interpolation. Indeed, interpolations could involve more cues (like post-release F0), and almost certainly will involve different ranges, including negative VOT as shown in Figure \ref{fig:examples}. The goal is instead to have a comparison case for 1) evidence of the Ganong effect, and 2) general perception of these particular TTS stimuli when cues are tightly controlled. 

\subsection{Perception experiments}

We implemented two perception experiments online, recruiting participants from Prolific \cite{prolific}. Participants were recruited subject to the following filters on Prolific: self-reporting no hearing deficits, and being a monolingual speaker of English born and resident in the US (as the TTS model was trained based on an American English speaker). The experiment received ethical approval from the University of Edinburgh PPLS Ethics review board (298-2223/5). Participants provided informed consent and were paid for their time, with the experiment lasting approximately 15 minutes. Two parallel speech perception experiments differed only whether in the stimuli were created by TTS interpolation or the more traditional method. There were 40 participants recruited for each experiment, 80 total. %Comparisons between experiments are also therefore between-subjects. 
The experiment was a simple 2AFC categorisation task, in which participants categorised an auditory stimulus for initial stop voicing by clicking on a button which appeared. Participants were instructed that they would hear real and made up words and should identify the first sound they hear. Response options were labels (`P', `B',`T', `D',`K', `G' - the only two relevant options - e.g. P/B - appearing on a given trial). Use of the responses was exemplified in the instructions and, each appeared on the left/right an equal number of times (i.e. `P' appeared on the left half of the time). There were 66 unique stimuli (of either kind), 11 steps for each word frame. Each unique stimulus was repeated a total of 4 times in fully randomised order, yielding 264 trials per participant, and 10,560 for each experiment.

\subsubsection{Method comparison analysis}

In order to assess perception of both types of continua and evidence for the Ganong effect in each, we fit a combined model which aggregated the response from both experiments. The model was a Bayesian mixed-effects logistic regression (Bernoulli family), fit in brms \cite{burkner2017brms}. The dependent variable was listeners' categorisation response,  voiced mapped to 0, voiceless mapped to 1. The fixed effects in the model were continuum step, which was standardised so that, for both types of continua, the value of 1 mapped to the voiced endpoint and the value of 11 mapped to the voiceless endpoint, and then centred and scaled. Each place of articulation (bilabial, alveolar, velar) was also included as a fixed effect, and was deviation coded, such that the intercept in the model will be for the grand mean. We also included continuum type (TTS interpolation versus traditional) and word endpoint (voiced versus voiceless) as fixed effects, also deviation coded. The interaction between all fixed effects was included. Random effects included by-speaker random intercepts and random slopes for all within-speaker fixed effects (place of articulation, word endpoint, and continuum step) and their interaction. %Given this structure, we estimate stimulus-method specific estimates for continuum step, and for word endpoints, using emmeans \cite{emmeans}. 
Priors for the intercept and fixed effects were specified as weakly informative student t priors centred on 0, with 3 degrees of freedom and a scale factor of 2.5; other priors were kept at brms defaults.\footnote{The model was set to run 5,000 iterations in each of four chains, with a burn in period of 1,000 iterations, retaining 4,000 in each chain for inference. The model was fit with an adapt\_delta setting of 0.999 and a max\_treedepth value of 12. Convergence was confirmed by inspections of $\hat{R}$  and bulk and tail ESS values}

\subsubsection{Acoustics based analysis}

To assess the impact of the three measured cues,  we fit a model to the TTS interpolation stimuli responses (only), predicting the log-odds of a voiceless response as a function of VOT, onset F0 (computed as F0 in the first 10\% of the vowel), and post-release vowel duration. Each of these was centred and scaled, and fit as fixed effects within the same model, importantly \textit{without} an interaction as they are correlated (as will be shown). This amounts to modelling the ``direct effect'' of each acoustic parameter (e.g., \citealp{rucker2011mediation}), that is, an effect estimated at the reference level of other fixed effects (their mean based on centring), effectively controlling each fixed effect in relation to the others. Random effects were by-subject intercept and random slopes for fixed effects, otherwise fit with the aforementioned specifications. 

\section{Results}
\begin{figure*}[!ht]
\includegraphics[width=\textwidth]{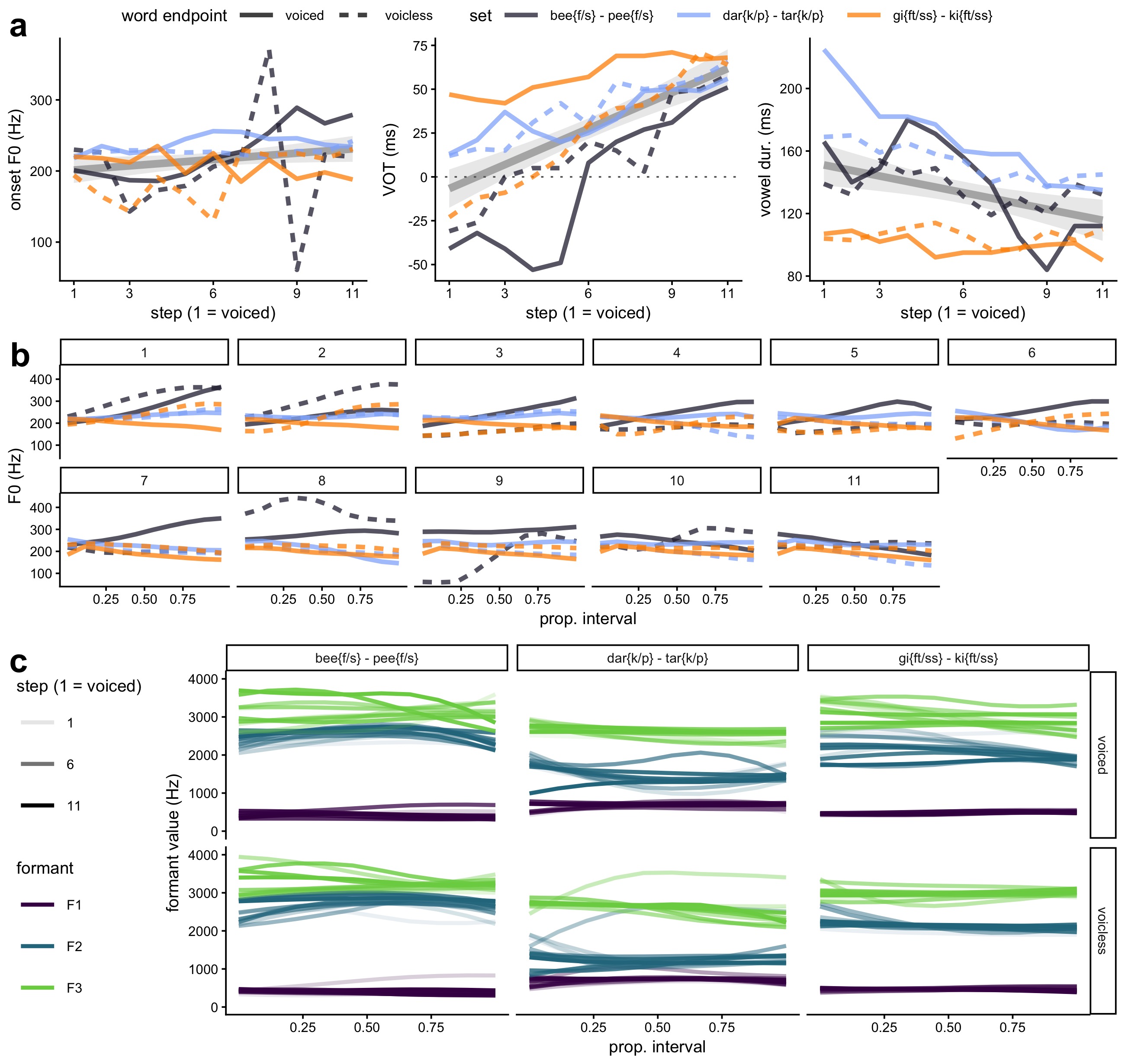}
  \caption{\textbf{Panel a}: TTS interpolation stimulus acoustics for onset F0, VOT and vowel duration, split by word set and voicing endpoint. \textbf{Panel b}: F0 contours for each TTS interpolated step (panels), word set and voicing endpoint. \textbf{Panel c}: Vowel formants (F1, F2, F3) over the timecourse of the vowel interval for each interpolated step (shading), word set (columns) and voicing endpoints (rows).}
\label{fig:acoustics}
\end{figure*}

\subsection{Text-to-Speech interpolation stimuli acoustics}
\label{blend_stim_acoustics}

In this section, in answer to research question (1a/1b) we examine the acoustics of the TTS interpolated outputs for the 66 unique stimuli (i.e., 6 11-step TTS interpolation steps). First, we consider how three cues to voicing (VOT, onset F0 and vowel duration) vary along the interpolated continuum. Additionally, we examine how F0 and formants change over the course of the vowel interval. The examples presented in Figure \ref{fig:examples} above are an illustration of how interpolation manifests along two continua. For both \{b/p\}eace and \{g/k\}iss, the exemplified voiced-dominant step shows negative VOT. We also observe that the F0 contour in \{b/p\}eace is rising from a low value, substantially different from that in \{g/k\}iss. Additionally, we observe that for the intermediate interpolations, a relatively short-lag VOT is present (15ms for \{b/p\}eace, 39ms for \{g/k\}iss). Finally, in the voiceless-dominant interpolations, VOT is longer (58 for \{b/p\}eace and 64 ms for \{g/k\}iss). 

These examples illustrate a general observation that can be seen in Figure \ref{fig:acoustics}a: onset F0, VOT and vowel duration all \textit{broadly} change in the expected fashion, i.e., as the TTS interpolation moves from voiced to voiceless, onset F0 and VOT increase, and vowel duration decreases. There is, however, a wide range of variation around these trends. Some continua have consistently higher values for a cue. For example, VOT for \{g/k\}ift is scarcely shorter than 50 ms across the continuum, while for \{g/k\}iss it ranges from approximately -25 ms to 60 ms. Several large deviations in onset F0 can also be noted. 

Figure \ref{fig:acoustics}b shows the F0 contours over the course of the segments vowel interval for each word endpoint and frame, with each facet of the plot representing an interpolated step (1-11). As can be seen, the general picture is one of variability: some contours rise to varying degrees, while some are relatively flat. The extreme values for onset F0 in Figure \ref{fig:acoustics}a can be seen to result from the global cross-vowel contour, for example a very high F0 contour and a low-to-high rise (dashed black lines in step 8 and 9 in Figure \ref{fig:acoustics}b). 

Figure \ref{fig:acoustics}c shows F1, F2 and F3 contours over the course of the segment's vowel interval for each word frame (in columns) and word endpoint (voiced/voiceless; in rows). Shading indicates the interpolation step (1-11). We considered that F1 lowering might occur as a correlate of voicing (e.g., \citealp{kingston2008internal}), but this does not appear to be the case. Here, we observe that formants vary to some extent, though not systematically as a function of interpolation step. It should thus generally be remarked that while the interpolations vary formant values, expected word frame (i.e. vowel) differences are present, and that variation does not seem to be systematic along the interpolated continua. 

In summary: the acoustic measures taken from the TTS interpolation steps evidence clear variability, both in the measured cues to voicing, and the cross-vowel F0 contour in particular. All three acoustic voicing measures do nevertheless change in (broadly) the expected direction. Given this outcome, the perception results will be particularly informative: will intermediate interpolations be perceived as ambiguous? Will endpoints be perceived as clear? Will the Ganong effect be evident? 

\subsection{Perception analysis: method comparison}

\begin{figure*}[!th]
\includegraphics[width=\textwidth]{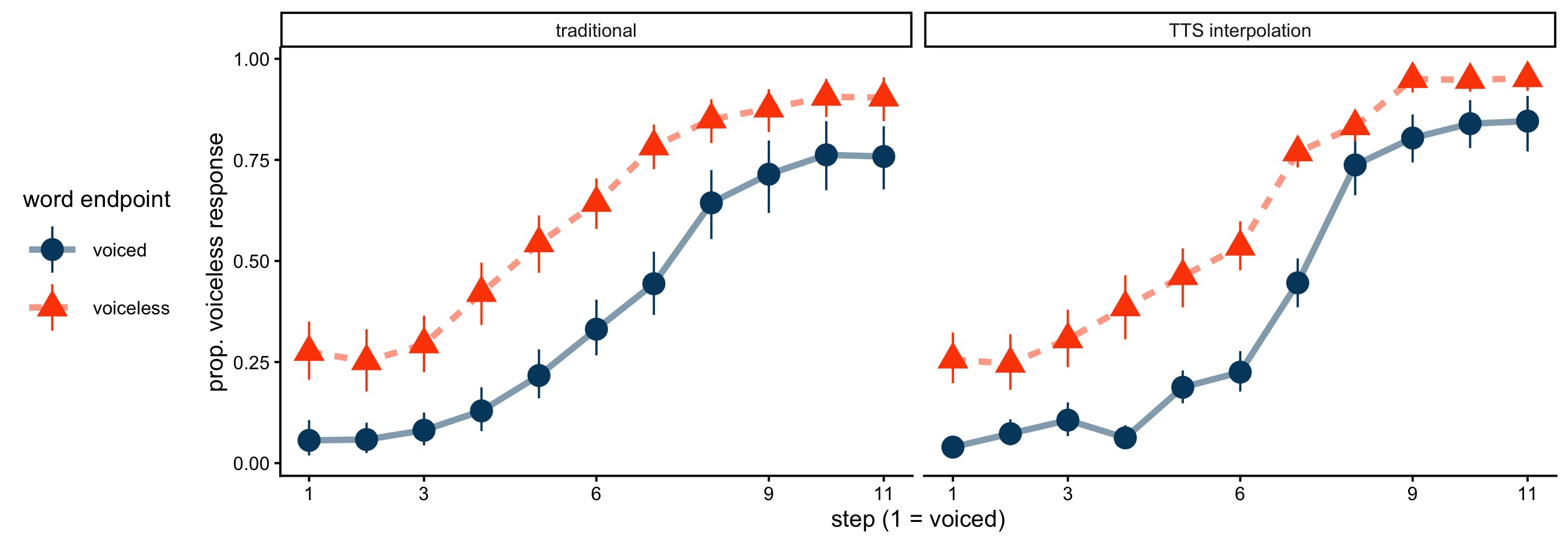}
  \caption{Categorisation of each type of continuum (panels) as a function of VOT and interpolation step (x-axis). The y-axis shows the prop. of voiceless /p,t,k/ responses. The word-endpoint variable is indicated by point and line colour. Error bars are 95\%CI bootstrapped from by-participant means in the raw data.}
\label{fig:results1}
\end{figure*}

Research question (2a) asks if the Ganong effect is present for both the traditional and TTS interpolation stimuli. The perception results for the first model are shown in Figure \ref{fig:results1}. The main effect of word endpoint, given the deviation-coding scheme for the variables, indexes the Ganong effect. There was indeed a robust effect of the word-endpoint manipulation (in log odds: $\hat{\beta}$ = 2.35, 95\%CrI = [2.02,2.69]). A clear exclusion of zero in the posterior's estimate indicates a reliable effect, replicating \citet{ganong1980phonetic}, and many subsequent studies. Moreover, there was \textit{not} clear evidence for an interaction between this effect and continuum type ($\hat{\beta}$ = -0.17, 95\%CrI = [-0.83,0.49]). In other words, the effect is not clearly different for either type of continuum generation, which is visually evident in Figure \ref{fig:results1}. The estimated marginal effect for word frame in each continuum type, indexing the Ganong effect, is comparable in size (traditional $\hat{\beta}$ = 2.44; TTS interpolation $\hat{\beta}$ = 2.26). It is also clear from the responses shown in Figure \ref{fig:results1}, that there is a broadly monotonic change across steps of the TTS interpolated continuum, fairly well anchored at each end (though this is moderated by the Ganong effect). The innermost steps are also relatively ambiguous. There was indeed a clear effect of changing the continuum step marginalised across continuum types ($\hat{\beta}$ = 3.07, 95\%CrI = [2.70,3.47]), which did not interact with stimulus type ($\hat{\beta}$ = -0.42, 95\%CrI = [-1.15,0.32]). This suggests that one continuum is not perceived more sharply or shallow-ly, and indeed, the TTS-interpolation continuum exerted a slightly stronger influence in listeners' responses ($\hat{\beta}$ = 3.28) as compared to the traditional method ($\hat{\beta}$ = 2.86). 

\subsection{Acoustics-based analysis}

In this section, we analysed listeners' responses to the TTS interpolation stimuli only as a function of three acoustic cues (i.e., VOT, onset F0, vowel duration). We expect these to influence the perception of voicing  in general (based on prior literature), and they appear to boradly change in the expected way in the TTS interpolation stimuli (with noted variability). 

\begin{figure*}[!t]
\includegraphics[width=\textwidth]{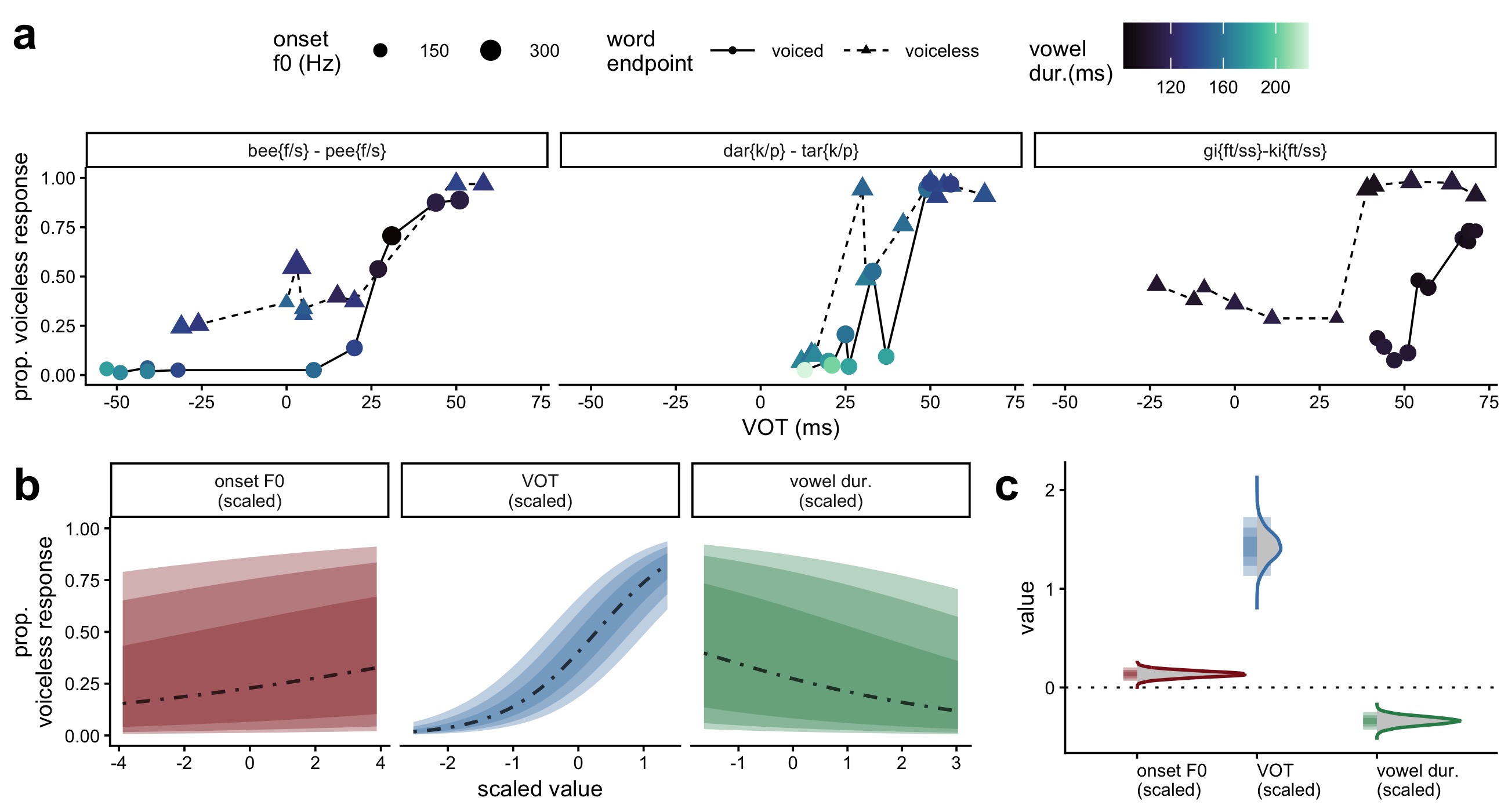}
  \caption{\textbf{Panel a}: responses grouped by unique stimulus for the TTS interpolations only, as a function of the acoustics. The x axis indicates VOT value, the y axis indicates listeners' empirical proportion of voiceless response. \textbf{Panel b}: model estimates showing the effect of each of three acoustic parameters on voiceless responses, lines indicate medians and ribbons index 50\%, 80\% and \%95 CrI. \textbf{Panel c}: Posterior distribution for the three parameters illustrating model certainty and relative effect size. The sampled distribution is displayed in grey, and the shading of the bar underneath indicates index 50\%, 80\% and \%95.}
\label{fig:results2}
\end{figure*}

The raw empirical data giving listeners' responses based on acoustics is shown in Figure \ref{fig:results2}a. VOT is shown on the x-axis, vowel duration is shown based on the colouration of the points, and onset F0 is indicated by point size. The voiced/voiceless word endpoint is shown by line type and shape, with a line connecting each continuum series. The model estimates for voiceless responses based on each of the three acoustic parameters are shown across each (scaled) continuum in Figure \ref{fig:results2}b, with the posterior distribution for each parameter value. Onset F0 exerted a small, non-zero, and positive effect, such at that an increase in onset F0 increases the proportion of voiceless responses increases (in log odds: $\hat{\beta}$ =  0.14, 95\%CrI = [0.07,0.20]). VOT exerted a substantially larger positive effect ($\hat{\beta}$ =  1.43, 95\%CrI = [1.13,1.73]), showing that numerical increases in VOT lead to increases in voiceless stop responses. Finally, vowel duration showed a small, non-zero, and negative effect ($\hat{\beta}$ =  -0.34, 95\%CrI = [-0.43,-0.25]), showing that as vowel duration increases (becomes longer) voiceless responses decrease. 
 We thus see a contribution of each cues in listeners' categorisation of the TTS interpolation steps, when modelling their direct effect (i.e., at the mean value of the other cues). 
 %By including each parameter in the model, we effectively estimate the effect of each at the reference level of the others (in here, the mean, given the scaling of each). 
 This analysis allows us to conclude that, not only are the interpolation steps changing multiple cues to voicing (in an albeit noisy fashion), but \textit{also} that listeners are using each of them in their categorisation of the TTS interpolations. Moreover, we estimate a sort of relative perceptual cue weighting, as shown in Figure \ref{fig:results2}c.  VOT, as expected, has a much larger effect than the other cues, aligning with expectations from prior literature (e.g., \citealp{idemaru2011word,toscano2012cue}).  

\section{Discussion and conclusion}

In this study we set out to examine how TTS interpolation continua may be applied to stimulus generation for speech perception research. Examining cues to word-initial stop voicing we asked: how are the contrasts realised in the TTS-interpolation space? Secondly, how are the stimuli perceived? We tested this with a well-established effect (the Ganong effect) and compared perception of the TTS interpolation stimuli to those which were generated from the TTS continuum endpoints using the cut-back and replace method for VOT manipulation \cite{winn2020manipulation}. 

In terms of the acoustics produced in TTS interpolations, we observed that three cues to voicing varied in the expected way, with notable variation, and some non-linearities. There was also clear variation in the F0 contour over the course of the vowel, and some variation in vowel formants. 

To the question of perception, despite these differences in how the stimuli were generated, TTS-interpolated continua elicited a clear Ganong effect, similar to that observed with traditional VOT-manipulated stimuli. The comparable lexical effect despite multidimensional acoustic variation suggests that TTS interpolation provides a viable alternative for generating phonetic continua in studies of lexical influences on phonetic categorization. Two notable, and perhaps reassuring outcomes from the perception experiments can be emphasised here. First, while variability in the acoustic cues we measured was rampant, perceptual responses were comparably well-anchored to those from the traditional method, and while categorisation appeared slightly more jagged, it shifted monotonically, and showed a comparable lexical influence. In other words, the acoustic variability in the stimuli was not detrimental to either of these observed outcomes. Secondly, generally-expected cue weighting for the three measured voicing cues was also observed; even in the face of such variability, listeners relative reliance on different cues comports with expectations.

\subsection{Future directions of Text-to-Speech interpolation}  

While manual stimulus creation can result in some unnaturalness, it remains unclear whether the TTS interpolation approach produces more perceptually natural stimuli and whether it offers an advantage over traditional VOT manipulation. This could be assessed in future work by asking for explicit naturalness judgements. From a practical standpoint, TTS interpolation reduces the need for manual acoustic manipulation. As such, the method can generate many continua quickly, offering substantial time saving when many continua are generated. 
 
 However, the suitability of each method ultimately depends on the research questions being investigated. If the objective is to investigate the contribution of individual acoustic cues to phonetic categorization, traditional methods that allow independent manipulation of specific acoustic parameters are certainly more appropriate. Given the notable variability across the measured acoustic correlates, it is clear that TTS interpolation, as implemented, is \textit{not} a well-suited method in the case where the researcher is interested in a specific cue or set of cues and wishes to control cue values directly. However, the observed multidimensional acoustic interpolation offers an opportunity to investigate whether perceptual phenomena established through manipulation of a single acoustic cue also emerge when multiple acoustic dimensions co-vary. 
 
 TTS interpolation thus provides an opportunity for examining the generalizability of established perceptual phenomena beyond the specific acoustic manipulations traditionally used to investigate them. TTS interpolation appears to be suitable for experimental applications where the goal is to investigate influences like the Ganong effect and the purpose of the continuum is effectively to generate a range of clear and ambiguous stimuli. 
 
 Another promising application of TTS interpolation is studying phonological contrasts that depend on multiple acoustic cues and for which traditional stimulus manipulation is more challenging. These could be, for example, Korean laryngeal contrasts which involve (substantial) changes in voice onset time, voice quality and F0 \cite{kang2014voice}, or ATR contrasts in languages with ATR harmony systems, which are also acoustically complex \cite{casali2008atr}. This is, of course, subject to viable TTS models existing in the target language.  Spectral blending via tools like TANDEM-STRAIGHT \cite{kawahara2011technical} is useful in many cases, it too can be time intensive and be limited in success when blended intervals are larger, encompassing e.g., vowel-consonant sequences.

 %is there a good example of where this is true? I'm just speculating so far. I can think of how it makes sense for something like prominence for sure. speaker, prominence, prosodic / paralinguistic categories, accent have been done in TTS literature but not speech perception work
% what about going beyond speech perception - characteristics of a speaker? sociolinguistics studies

 Considering applications beyond segmental continua, TTS interpolation may also prove to be useful for investigating perceptual categories that are difficult to define or manipulate in terms of specific acoustic parameters. Previous work on TTS interpolation has explored speaker identity and emotion (e.g., \citealp{liu2025interpolating, francis2025interpolating, um2020emotional}), suggesting potential applications for perceptual studies of other speech characteristics, such as prosodic prominence, accent, or gender. These applications would depend on whether the relevant characteristics are represented in a TTS model in a way that allows meaningful interpolation; such as an input label for control. Therefore, future work with TTS interpolation could extend the range of speech characteristics for which continua can be generated, potentially for perceptual research beyond segmental/phonological categories.

In conclusion, we believe this method may prove useful and effective for certain applications, particularly when creating many different continua or when manipulating acoustically-complicated contrasts. Future work can thus fruitfully extend these results along those lines.

\subsection*{Conflict of interest statement}

The authors declare no conflict of interest. 

\subsection*{Data availability and ethical approval}

The perception data, analysis script, and stimuli for the study are available on Zenodo at \url{https://zenodo.org/records/24716734}. 

The experiments received ethical approval from the University of Edinburgh PPLS Ethics review board (298-2223/5).

%\subsection{Conclusion}

%In this study we explored how TTS interpolation for phonetic continua is produced (in terms of acoustic output) and perceived (in comparison to a controlled manipulation of VOT). Variability in interpolated blends, especially in overall pitch contour, was evident. Nevertheless perceptual responses were relatively stable and comparable to the controlled case. Further, expected cue weighting was also observed. 

% we may not have space for this! we can see if we can add a bit without exceeding 12 pages. But I think we dont strictly need it 
%I put this as a place holder for now because I realized that we had not started this section
\nocite{dmitrieva2015phonological}
\bibliography{refs}

\end{document}